\documentclass[aps,prd,reprint,preprintnumbers,showpacs,nofootinbib,superscriptaddress,longbibliography]{revtex4-2}
\usepackage{natbib}

\usepackage[utf8]{inputenc}
\usepackage[T1]{fontenc}
\usepackage[english]{babel}

\usepackage{amsmath,amsfonts,amssymb}
\usepackage{mathtools}
\usepackage{mathrsfs}
\usepackage{tensor}
\usepackage{accents}
\allowdisplaybreaks

\usepackage{graphicx}
\usepackage[dvipsnames]{xcolor}

\usepackage{etoolbox}
\usepackage{xspace}

\setcitestyle{numbers,comma,square}

\usepackage{hyperref}
\hypersetup{colorlinks=true, linkcolor=Blue, citecolor=Blue, filecolor=Blue, urlcolor=Blue}
\usepackage[capitalize,nameinlink]{cleveref}
\crefname{equation}{Eq.}{Eqs.}
\Crefname{equation}{Eq.}{Eqs.}
\crefname{figure}{Fig.}{Figs.}
\Crefname{figure}{Fig.}{Figs.}
\crefname{section}{Sec.}{Secs.}
\Crefname{section}{Sec.}{Secs.}
\creflabelformat{equation}{#2(#1)#3}
\AddToHook{cmd/appendix/before}{\crefalias{section}{appendix}}

\makeatletter
\renewcommand{\paragraph}{%
\@startsection{paragraph}{4}%
{\z@}{1.21ex \@plus 1ex \@minus .2ex}{0.9em}%
{\normalfont\normalsize\bfseries}%
}
\usepackage{titlesec}
\newrobustcmd{\pea}[1]{\emph{#1}\textbf{.\ \ \ ---}}
\titleformat{\paragraph}[runin]{\normalfont\normalsize\bfseries}{\emph\theparagraph}{1em}{\pea}
\titleformat{\section}[block]{\normalfont\bfseries\centering}{\MakeUppercase\thesection}{1em}{\MakeUppercase}
\makeatother

\makeatletter \def\switch@array{}\makeatother

\let\polishl\l\DeclareUnicodeCharacter{0142}{\polishl}\def\l{\lambda}
\let\PolishL\L\DeclareUnicodeCharacter{0141}{\PolishL}\def\L{\Lambda}

\def\tr{{\rm tr}}

\newcommand{\be}{\begin{equation}}
\newcommand{\ee}{\end{equation}}
\newcommand{\bea}{\begin{equation}\begin{aligned}}
\newcommand{\eea}{\end{aligned}\end{equation}}

\usepackage{tensor}
\usepackage{todonotes}
\usetikzlibrary{decorations.pathmorphing}
\tikzset{
  graviton/.style={decorate, decoration={snake, amplitude=1.6pt, segment length=6pt}},
  connection/.style={dashed, thick},
  blob/.style={circle, draw, thick, fill=gray!45, minimum size=12pt, inner sep=0pt}
}

\newcommand{\kns}{\Gamma}
\newcommand{\gfull}{g}
\newcommand{\hfull}{h}
\newcommand{\Gfull}{G}
\newcommand{\Hfull}{H}
\newcommand{\gbg}{{g_\mathrm{bg}}}
\newcommand{\Gbg}{{G_\mathrm{bg}}}
\newcommand{\Hbg}{{H_\mathrm{bg}}}
\newcommand{\Hq}{\hat{H}}
\newcommand{\hbg}{{h_\mathrm{bg}}}

\newcommand{\covdbg}{{\nabla_\mathrm{bg}}}
\newcommand{\gammabg}{{\bar{\Gamma}_\mathrm{bg}}}
\newcommand{\etaden}{\mathring{\eta}}
\newcommand{\dimD}{D}
\newcommand{\knsbg}{{\Gamma_\mathrm{bg}}}
\newcommand{\knsq}{{\hat{\Gamma}}}
\newcommand{\Rbg}{{R_\mathrm{bg}}}
\newcommand{\knsShift}{S}

\begin{document}

\title{\emph{Connection Green's functions are never needed in first-order quantum gravity}}

\author{Carlo Marzo}
\email{carlo.marzo@kbfi.ee}
\affiliation{Laboratory for High Energy and Computational Physics, NICPB, R\"{a}vala 10, Tallinn 10143, Estonia}

\author{Leonardo Torcellini}
\email{leonardo.torcellini@unisalento.it}
\affiliation{Dipartimento di Matematica e Fisica ``E. De Giorgi'', Università del Salento, Via Arnesano, 73100 Lecce, Italy}

\begin{abstract}
We clarify, with a diagrammatic argument, that in the Palatini, or cubic, formulation of
gravity, Green's functions with external connection legs are never needed, nor do they
require renormalization, for any physical use. We thereby prove the equivalence with the
metric approach by a route alternative to those in the previous literature. We embrace the
simple cubic formalism as the optimal setting for radiative computations in gravity, and
extend the state of the art of cubic computations to the case of a non-minimally coupled
scalar field.
\end{abstract}

\maketitle

\paragraph*{Introduction} \label{intro}

Whatever the ultraviolet (UV) completion of gravity turns out to be, Wilsonian or
otherwise~\cite{Dvali:2011th,Percacci:2012mx,Dvali:2010ns,Niedermaier:2006wt,Percacci:2005wu}, the low-energy effective field theory (EFT) approach
is expected to remain a clear and economical tool, both to parametrize the
sub-Planckian perturbative regime and to clarify how general relativity (GR) and
quantum mechanics fit together~\cite{Donoghue:1994dn,Donoghue:1993eb,Bjerrum-Bohr:2013bxa,Burgess:2003jk,Feynman:1963ax}.
A precedent is the continued success of EFTs describing particular regimes of the
Standard Model, notably chiral perturbation theory (ChPT) as the low-energy
description of QCD.

Nevertheless, the remoteness of the scale at which the UV regime is expected to set
in, together with tensions with cosmological observations, continues to motivate the
exploration of alternatives to the minimal metric Einstein--Hilbert formulation.

A community favourite among these is the Palatini formulation of gravity, in its many variants.
In its broadest form, this approach encompasses the metric-affine and teleparallel
families; in its most conservative form, it provides an equivalent rewriting of the
Einstein--Hilbert action, at least at the classical level. We focus on the latter.

Broadly speaking, we distinguish three main uses of the Palatini formulation.
The first regards it as an economical tool to simplify the perturbative vertex
structure of the theory: the infinite tower of graviton self-interactions is
traded for a single cubic vertex. The idea goes back to Deser's work on
self-coupling~\cite{Deser:1969wk}, and was later extended and formalized by Cheung
and Remmen~\cite{cheungHiddenSimplicityGravity2017}. In short, instead of expanding
the Einstein--Hilbert action in powers of the metric perturbation, one adopts the
first-order form
\begin{equation}
    \label{eq:EH_kns}
    \begin{split}
        \mathcal{L}_\mathrm{EH} = -\frac{2}{\kappa^2}\, \Gfull^{\mu\nu}\bigl(&\partial_\lambda \tensor{\kns}{^\lambda_\nu_\mu} - \partial_\nu \tensor{\kns}{^\lambda_\lambda_\mu}\\
        &+ \tensor{\kns}{^\lambda_\lambda_\rho}\tensor{\kns}{^\rho_\nu_\mu} - \tensor{\kns}{^\lambda_\nu_\rho}\tensor{\kns}{^\rho_\lambda_\mu}\bigr)
    \end{split}
\end{equation}
where $\Gfull^{\mu\nu}=\sqrt{-g}\,g^{\mu\nu}$ is the Goldberg density and
$\tensor{\kns}{^\lambda_\mu_\nu}$ an independent connection, which is never solved
for: it is an auxiliary field, with an algebraic equation of motion. Since the
Lagrangian is linear in $\Gfull^{\mu\nu}$, expanding it as
$\Gfull^{\mu\nu} = \etaden^{\mu\nu} - \kappa \Hfull^{\mu\nu}$ leaves a single cubic
interaction, and otherwise demanding computations, such as two-loop
ones~\cite{Abreu:2020lyk}, become more tractable.

The second use concerns the coupling to scalar matter. In the presence of a
non-minimal coupling $\xi\phi^2 R$, the metric and Palatini formulations are no
longer manifestly equivalent: the equation of motion of the connection becomes
$\phi$-dependent, and the resulting dynamics is parametrized differently from that of
the metric theory.

Finally, a more formal line of research asks whether the quantum theories built on
the two formulations differ, and whether they lead to distinguishable predictions.
A vast literature has addressed this question: Buchbinder and Shapiro computed the one-loop counterterms of
first-order gravity with the background field method, connection-dependent ones
included~\cite{Buchbinder:1983ys,Buchbinder:1984usw,Buchbinder:1985jc}, and a canonical
quantization based on a first-order formalism was developed by Gleiser, Holman and
Neto~\cite{Gleiser:1987cz}. More recently, the off-shell one-loop divergences of
first-order Einstein--Hilbert gravity with a scalar field were found to coincide
with those of 't~Hooft and Veltman~\cite{tHooft:1974toh,Alvarez:2017cvx}, and Brandt
and McKeon showed that the two formulations yield the same radiative corrections,
provided tadpoles can be discarded~\cite{Brandt:2016eaj}. The one-loop structure of
the cubic action, including the divergent connection two-point functions and the
graviton--connection mixing, was analyzed by
Alvarez, Anero and Martin~\cite{Alvarez:2025hym}; the equivalence of the background
effective actions of the two formulations was established in
general~\cite{Brandt:2025lkd}, and the Dyson--Schwinger equations of the first-order
theory were shown to constrain the Green's functions of the auxiliary
connection~\cite{Martins-Filho:2026qmk}. When the background connection is kept
independent of the background metric, the one-loop counterterms require additional
invariants built from its nonmetricity~\cite{Brandt:2026jri}. In most of these
works, Green's functions with external connection legs are computed, classified
or constrained alongside the graviton
ones~\cite{Buchbinder:1984usw,Buchbinder:1985jc,Alvarez:2025hym,Martins-Filho:2026qmk,Brandt:2026jri}.
Some of the resulting structures have no counterpart in the metric formulation,
and their harmlessness for graviton observables has to be argued a posteriori,
often at the cost of non-trivial computations.

In contrast, our claim is simple:
\begin{center}
     \itshape Green's functions with external connection legs are never needed.
\end{center}

Of course, this is different from saying that they cannot be computed. Here,
``needed'' refers to any physical use the theory can make of them, such as the
computation of amplitudes, under the fundamental requirement that the connection be an
auxiliary field, carrying no propagating degree of freedom. In metric-affine gravity,
for instance, where the connection generically propagates, the statement would obviously not
hold.

% Neither their renormalization nor their radiative generation plays any role, at
% any loop order, in graviton and matter correlators or in the S-matrix. Such
% functions never appear in isolation, nor as primitive divergences: whenever they
% occur as subgraphs, they are embedded in primitives whose external legs are
% gravitons and matter fields only. The connection-dependent sector can therefore
% be ignored altogether. We establish this first with an intuitive argument based
% on the background field method, and then with a formal diagrammatic proof.

This does not diminish the usefulness of the first-order formulation. As we
illustrate in this paper, it can provide a simpler perturbative framework, which we
use to extend loop computations in first-order quantum gravity to the
renormalization of pure gravity and of gravity coupled to scalar matter.
Diagrammatic rules that are intuitive in the metric formulation must be
reconsidered in the presence of auxiliary-field propagators, and we spell out
the rules that can be used consistently to renormalize the theory.

%reminder that the simplicity is preserved by our choice of gauge fixing, given that that simple expression is the only one contributing higher order vertices. 

\paragraph*{Simplicity of the Gravitational Action} \label{theoChap}
The freedom of field redefinitions leaves a wide choice of the fundamental
gravitational variable. As any practitioner soon finds out, a particularly convenient one
is not the metric itself, but the Goldberg density~\cite{goldbergConservationLawsGeneral1958}
\begin{equation}
    \label{eq:Gfull_def}
    \Gfull^{\mu\nu} \coloneqq \sqrt{-\gfull}\,\gfull^{\mu\nu}, \qquad
    \gfull \equiv \det(\gfull_{\mu\nu}),
\end{equation}
with $\Gfull_{\mu\nu}$ its inverse. In terms of the density and of an independent,
torsion-free connection $\tensor{\kns}{^\lambda_\mu_\nu}$, the Einstein--Hilbert action
takes the first-order form~\eqref{eq:EH_kns}~\cite{Deser:1969wk,cheungHiddenSimplicityGravity2017},
where $\kappa^2 \equiv 32\pi G_N$ and we use the mostly-minus signature. The connection
is an auxiliary field: its equation of motion is algebraic, and its solution is the
Levi-Civita connection of $\gfull_{\mu\nu}$. We work directly
with~\eqref{eq:EH_kns}, which is also the form implemented in our computation.

The propagating spin-2 field is contained in the fluctuation $\Hfull^{\mu\nu}$ of the
Goldberg density~\eqref{eq:Gfull_def} around flat space,
\begin{equation}
    \label{eq:Hfull_def}
    \Gfull^{\mu\nu} \eqqcolon \etaden^{\mu\nu} - \kappa \Hfull^{\mu\nu},
\end{equation}
where $\etaden^{\mu\nu}$ denotes the Goldberg density of the flat metric.
Since~\eqref{eq:EH_kns} is linear in $\Gfull^{\mu\nu}$, the expansion terminates, and
the only interaction is the cubic vertex $\Hfull\kns\kns$. The quadratic part, however,
mixes $\Hfull$ and $\kns$. The mixing is removed by the simple shift
\begin{equation}
    \label{eq:kns_shift}
    \tensor{\kns}{^\lambda_{\mu\nu}} \to \tensor{\kns}{^\lambda_{\mu\nu}}
    + \kappa\,\tensor{\knsShift}{^\lambda_{\mu\nu}}[\Hfull],
\end{equation}
where $\knsShift$ is a linear functional of $\partial\Hfull$, given
in~\eqref{eq:knsShift_def}. The shift, being linear in $\Hfull$, preserves the
polynomial structure, and the Lagrangian becomes, schematically,
\begin{equation}
    \label{eq:L_diag_schematic}
    \begin{split}
        \mathcal{L}_\mathrm{EH} \sim& \; \frac{1}{\kappa^2}\,\kns\,\kns + \partial\Hfull\,\partial\Hfull\\
        &+ \frac{1}{\kappa}\,\Hfull\,\kns\,\kns + \Hfull\,\kns\,\partial\Hfull
        + \kappa\,\Hfull\,\partial\Hfull\,\partial\Hfull .
    \end{split}
\end{equation}
The full expression, together with a more detailed description of the definitions and
tools we use, is given in \cref{app:expansion}, see in particular~\eqref{eq:L_diag}.
The resulting structure is exact: it trades the infinite tower of graviton
self-interactions for a Lagrangian with diagonal kinetic terms and cubic interactions
only. In the quadratic part, the connection enters without derivatives, so that its
propagator is a pure, momentum-independent contact term.

\paragraph*{Background field method} \label{bgfChap}
The polynomial structure of~\eqref{eq:L_diag_schematic} lends itself to any
standard quantization procedure. We adopt the background field
method~\cite{abbottBackgroundFieldMethod1981,abbottIntroductionBackgroundField1982},
mainly because its output is easy to interpret: the effective action is invariant
under background gauge transformations, so that each Green's function of background
fields obeys simple Ward identities, which provide a direct check of the
computation. The implementation is straightforward. The fluctuation of the metric
density is split into a background and a quantum part,
\begin{equation}
    \label{eq:bg_split}
    \Hfull^{\mu\nu} = \Hbg^{\mu\nu} + \Hq^{\mu\nu},
\end{equation}
so that, defining the background density
\begin{equation}
    \label{eq:Gbg_explicit}
    \Gbg^{\mu\nu} \coloneqq \etaden^{\mu\nu} - \kappa \Hbg^{\mu\nu},
\end{equation}
one has, exactly to all orders in $\kappa$,
\begin{equation}
    \label{eq:Gfull_split}
    \Gfull^{\mu\nu} = \Gbg^{\mu\nu} - \kappa \Hq^{\mu\nu}.
\end{equation}
Following the usual path in the
literature~\cite{Buchbinder:1984usw,Brandt:2025lkd,Brandt:2026jri}, the connection
is split in the same way,
\begin{equation}
    \label{eq:kns_bg_split}
    \tensor{\kns}{^\lambda_{\mu\nu}} = \tensor{\knsbg}{^\lambda_{\mu\nu}} + \tensor{\knsq}{^\lambda_{\mu\nu}},
\end{equation}
where the background connection $\knsbg$ is either kept independent of the
background metric~\cite{Brandt:2026jri}, or identified with the Levi-Civita
connection of $\gbg$~\cite{Brandt:2025lkd}. We will show that this second split is
in fact unnecessary. As required by this manifestly covariant approach, the gauge is
fixed by terms invariant under background transformations.

The choice of the background field method implies a small trade-off. In a conventional
BRST quantization around flat space, without the requirement of background gauge covariance,
the gauge-fixing term can be chosen quadratic in the quantum fields and generates no
additional vertices, keeping the purely cubic structure intact. We nevertheless adopted the
background field method, which we found more intuitive and easier to control. The price
is moderate: vertices with more than three legs never originate from the curvature, but
only from the much simpler gauge-fixing and ghost terms.

\paragraph*{Diagrammatics of First Order Gravity} \label{FOChap}
Up to this point, we have not deviated from the standard treatment of first-order
gravity. Computing loop amplitudes in the customary background-covariant way, one
encounters features peculiar to the first-order formulation, such as UV-divergent
Green's functions with external connection legs. To retain predictivity, one is
then forced to add to the effective action a family of connection-dependent local
operators, whose number grows with the loop order. The main argument of this work
stems from a simple question: {\emph{what would these operators be used for?}}

\begin{figure}[t]
    \centering
    \begin{tikzpicture}[baseline=(c.base)]
        \node[blob] (L) at (0,0) {};
        \node[blob] (R) at (2.4,0) {};
        \coordinate (c) at (1.2,0);
        \draw[connection] (-1.3, 1.0) node[left] {$\kns$} -- (L);
        \draw[connection] (-1.3,-1.0) node[left] {$\kns$} -- (L);
        \draw[graviton] (L) -- node[above=3pt] {$\Hfull$} (R);
        \draw[graviton] (R) -- (3.7, 1.0) node[right] {$\Hfull$};
        \draw[graviton] (R) -- (3.7,-1.0) node[right] {$\Hfull$};
    \end{tikzpicture}
    \caption{Contribution to a four-point function with two external connections
    (dashed) and two external gravitons (wavy). The filled blobs are 1PI effective
    vertices, joined by an $s$-channel graviton propagator.}
    \label{fig:conn_annihilation}
\end{figure}
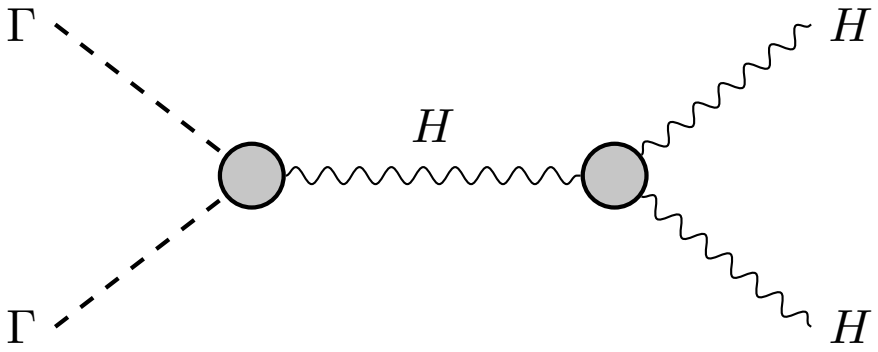

Each such operator describes the local part of a one-particle-irreducible (1PI)
loop function, and such functions are in turn composed into tree diagrams to build
full amplitudes. Consider, for instance, a contribution to the four-point function
describing the production of two gravitons from the annihilation of two connections.
As shown in \cref{fig:conn_annihilation}, an effective connection--connection--graviton vertex
is joined, through an $s$-channel graviton propagator, to an effective
three-graviton vertex.

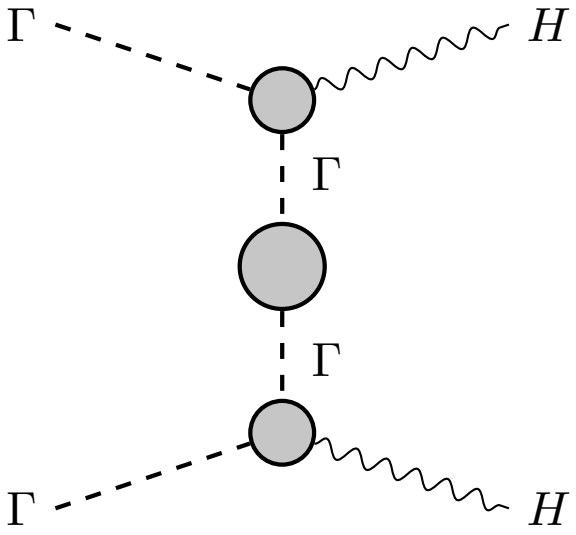
\begin{figure}[t]
    \centering
    \begin{tikzpicture}
        \node[blob] (T) at (0, 1.1) {};
        \node[blob] (B) at (0,-1.1) {};
        \node[blob, minimum size=16pt] (S) at (0, 0) {};
        \draw[connection] (-1.5, 1.6) node[left] {$\kns$} -- (T);
        \draw[connection] (-1.5,-1.6) node[left] {$\kns$} -- (B);
        \draw[graviton] (T) -- (1.5, 1.6) node[right] {$\Hfull$};
        \draw[graviton] (B) -- (1.5,-1.6) node[right] {$\Hfull$};
        \draw[connection] (T) -- node[right=2pt, pos=0.45] {$\kns$} (S);
        \draw[connection] (S) -- node[right=2pt, pos=0.55] {$\kns$} (B);
    \end{tikzpicture}
    \caption{$t$-channel contribution to the process of \cref{fig:conn_annihilation}.
    The exchanged line is a connection (dashed), and the central blob is its 1PI
    self-energy; the other blobs are 1PI effective vertices.}
    \label{fig:conn_tchannel}
\end{figure}

The corresponding $t$-channel contribution is shown in
\cref{fig:conn_tchannel}: two effective connection--connection--graviton vertices
are joined by a connection propagator, dressed with its own self-energy.

Each filled blob represents a 1PI Green's function, chained with the other blobs
into full amplitudes. The divergent parts of 1PI functions with external connection legs
have been investigated at length in the
literature~\cite{Buchbinder:1984usw,Buchbinder:1985jc,Alvarez:2025hym,Brandt:2026jri}.
To assess what role they actually play, recall a key feature of our setup: after
the shift~\eqref{eq:kns_shift}, there is no quadratic mixing between the graviton
and the connection, see~\eqref{eq:L_diag_schematic}. There are three ways in which such
functions could enter a physical computation.

The first is as external states, and it is ruled out trivially. The connection
propagator is algebraic: it has neither a pole nor any momentum dependence. The
LSZ reduction, which extracts the residue at the pole of each external line,
therefore sets to zero any amplitude with an external connection, such as those of
\cref{fig:conn_annihilation,fig:conn_tchannel}. Since there is no kinetic mixing,
the connection cannot reach the external states through a graviton line either.
External connection legs never appear in physical amplitudes.

This is far from surprising, and might suggest treating the Green's functions of
the connection like those of the Faddeev--Popov ghosts, which also never appear as
external states. The analogy fails, however, as soon as internal lines are cut. A
ghost line has a pole, and its cut gives a non-vanishing contribution that is
essential for unitarity. A connection line is a contact term: it carries no
discontinuity, and therefore cannot contribute to any unitarity cut.

The last possibility is that these functions enter the renormalization of
higher-loop diagrams as subdiagrams. We will show that this is never the case: their
renormalization can always be absorbed into larger effective vertices, whose
external legs are gravitons and matter fields only. Simply put, \emph{they are an
unnecessary intermediate step, which can be bypassed, more economically, by working
directly with the purely gravitational Green's functions.}

\begin{figure}[t]
    \centering
    \begin{tikzpicture}
        % (a) connection self-energy
        \draw[connection] (-1.0,0) node[left] {$\kns$} -- (0,0);
        \draw[graviton] (0,0) arc (180:0:0.6);
        \draw[graviton] (0,0) arc (180:360:0.6);
        \draw[connection] (1.2,0) -- (2.2,0) node[right] {$\kns$};
        \node at (0.6,-1.25) {(a)};
        % (b) connection-connection-graviton vertex
        \begin{scope}[xshift=4.0cm]
            \coordinate (A) at (0, 0.6);
            \coordinate (B) at (0,-0.6);
            \coordinate (C) at (1.0,0);
            \draw[connection] (-0.9, 1.1) node[left] {$\kns$} -- (A);
            \draw[connection] (-0.9,-1.1) node[left] {$\kns$} -- (B);
            \draw[graviton] (A) -- (B);
            \draw[graviton] (A) -- (C);
            \draw[graviton] (B) -- (C);
            \draw[graviton] (C) -- (2.0,0) node[right] {$\Hfull$};
            \node at (0.5,-1.25) {(b)};
        \end{scope}
    \end{tikzpicture}
    \caption{One-loop contributions to (a) the connection self-energy and (b) the
    connection--connection--graviton vertex. Although they look 1PI, their
    connection legs end on contact propagators, so that they only appear as parts of
    larger 1PI diagrams with external gravitons.}
    \label{fig:conn_subdiagrams}
\end{figure}
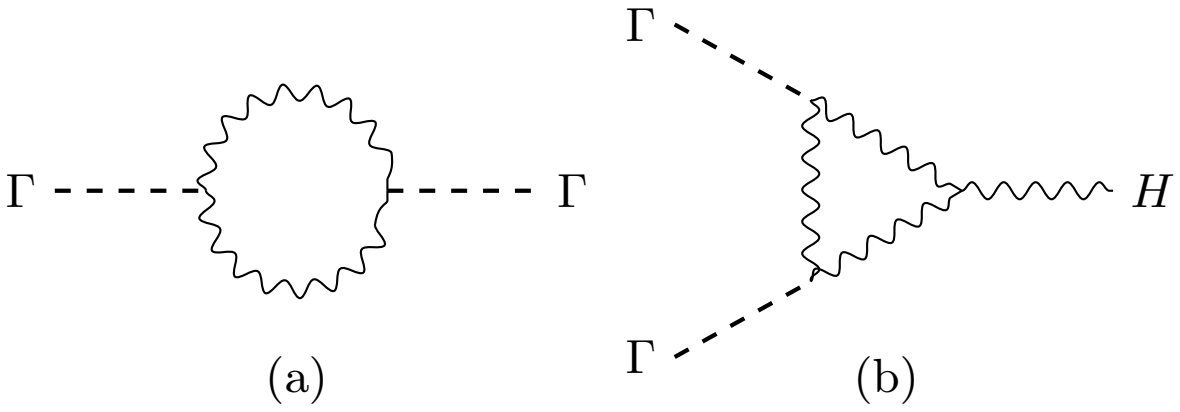

The point is that diagrams such as those of \cref{fig:conn_subdiagrams}, although
they look like 1PI diagrams, are not genuine 1PI building blocks. The connection
propagator is a pure contact term, a momentum-independent tensor in the space of
rank-3 tensors symmetric in one pair of indices. Since external connections never
reach physical amplitudes, every connection leg of these functions must end, through
such a contact, on a vertex of a larger diagram. They are therefore parts of 1PI
diagrams whose external legs are gravitons and matter fields only.

\begin{figure}[t]
    \centering
    \begin{tikzpicture}
        % (a) uncontracted
        \coordinate (L) at (0,0);
        \coordinate (R) at (3.0,0);
        \draw[graviton] (-0.9, 0.7) node[left] {$\Hfull$} -- (L);
        \draw[graviton] (-0.9,-0.7) node[left] {$\Hfull$} -- (L);
        \draw[connection] (L) -- (0.9,0);
        \draw[graviton] (0.9,0) arc (180:0:0.6);
        \draw[graviton] (0.9,0) arc (180:360:0.6);
        \draw[connection] (2.1,0) -- (R);
        \draw[graviton] (R) -- (3.9, 0.7) node[right] {$\Hfull$};
        \draw[graviton] (R) -- (3.9,-0.7) node[right] {$\Hfull$};
        \fill (L) circle (1.6pt);
        \fill (R) circle (1.6pt);
        \node at (1.5,-1.15) {(a)};
        % arrow
        \draw[->, thick] (1.5,-1.55) -- node[right] {\small contact lines shrunk} (1.5,-2.25);
        % (b) contracted
        \begin{scope}[yshift=-3.4cm]
            \coordinate (L2) at (0.9,0);
            \coordinate (R2) at (2.1,0);
            \draw[graviton] (-0.1, 0.7) node[left] {$\Hfull$} -- (L2);
            \draw[graviton] (-0.1,-0.7) node[left] {$\Hfull$} -- (L2);
            \draw[graviton] (L2) arc (180:0:0.6);
            \draw[graviton] (L2) arc (180:360:0.6);
            \draw[graviton] (R2) -- (3.1, 0.7) node[right] {$\Hfull$};
            \draw[graviton] (R2) -- (3.1,-0.7) node[right] {$\Hfull$};
            \fill (L2) circle (1.6pt);
            \fill (R2) circle (1.6pt);
            \node at (1.5,-1.15) {(b)};
        \end{scope}
    \end{tikzpicture}
    \caption{(a) The connection self-energy of \cref{fig:conn_subdiagrams}(a),
    attached through contact connection lines (dashed) to two
    graviton--graviton--connection vertices. The diagram is only apparently
    one-particle reducible: the connection propagator joins its endpoints with no
    momentum dependence, so its integrand coincides with that of the irreducible
    diagram in (b). (b) Shrinking the contact lines to points reveals a genuine
    1PI four-graviton diagram, which is the object that requires renormalization.}
    \label{fig:four_graviton}
\end{figure}
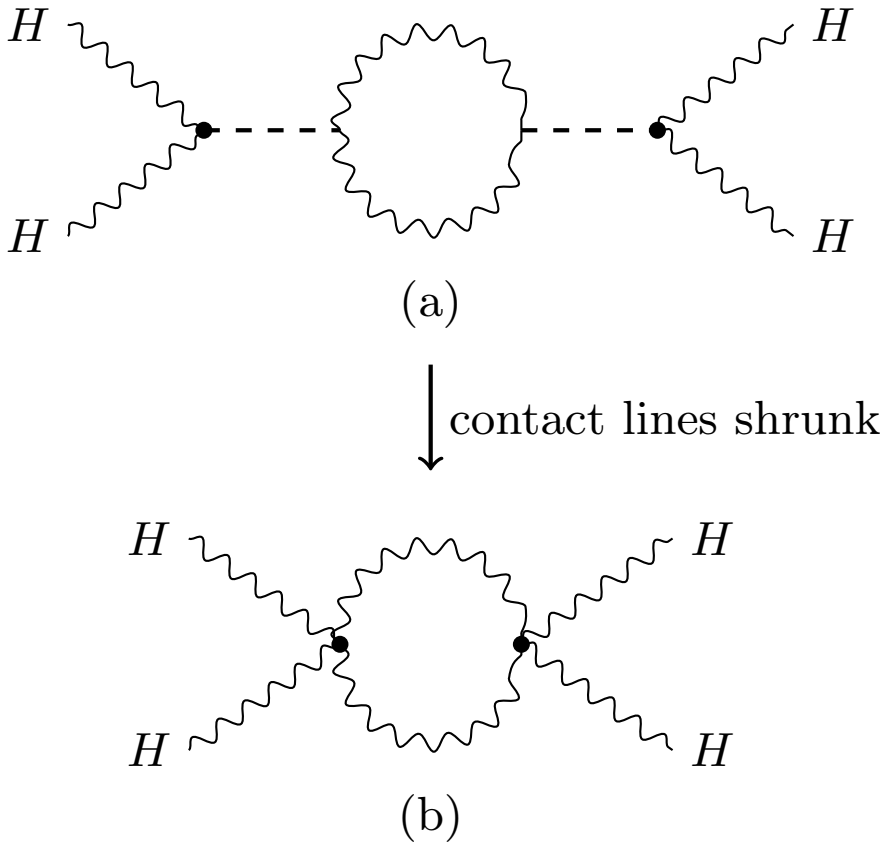

For instance, inserting the connection self-energy of \cref{fig:conn_subdiagrams}(a)
between two graviton--graviton--connection vertices, as in \cref{fig:four_graviton},
produces a genuine 1PI four-graviton diagram. Diagram (a) is only apparently
one-particle reducible: the connection propagator connects its two endpoints in a
momentum-independent way, acting as a contact that identifies them. Once the
contact lines are shrunk to points, the external gravitons attach directly to the
graviton loop, and the diagram is manifestly irreducible. It is this
diagram, and not its connection subdiagram, that requires renormalization.

This realization simplifies our quantization procedure, which can be pruned of
unnecessary ingredients. In particular, the background connection introduced
in~\eqref{eq:kns_bg_split} can be dropped altogether: the connection is treated as
a purely quantum auxiliary field. The background is then carried by the metric
density alone, and we fix the gauge with the background-covariant harmonic
condition
\begin{equation}
    \label{eq:FGF_def}
    F^\mu \coloneqq \covdbg_\alpha \Hq^{\alpha\mu}, \qquad
    \mathcal{S}_\mathrm{GF} = \int d^\dimD x\, \Gbg_{\mu\nu} F^\mu F^\nu,
\end{equation}
where $\covdbg$ is the covariant derivative of the background metric, acting on
tensor densities. The corresponding ghost action and the remaining definitions are
collected in \cref{app:GF}.

As anticipated, while the action~\eqref{eq:L_diag_schematic} is exactly cubic, the
gauge-fixing and ghost terms are not. They contain the inverse background density $\Gbg_{\mu\nu}$, an
infinite series in $\Hbg$ by~\eqref{eq:HfullInv_def}, and the background
Christoffel symbols, which are non-polynomial in $\Hbg$ through the determinant
in~\eqref{eq:det_relation}. In the background field method, these terms are
therefore the only source of vertices with an arbitrary number of background
gravitons. This is the price of manifest background invariance, which we accept for
the transparency it provides.

Direct computation and further analysis reveal other peculiarities of the
cubic-gravity diagrammatics, some more obvious than others, which we now present.
First, three classes of diagrams vanish identically in dimensional regularization.
(i)~\emph{Connection loops}: a loop made of connection lines only has no propagator
denominators, and its integrand is a polynomial $P(\ell)$ in the loop momentum, so that
\begin{equation}
    \label{eq:vanish_cycle}
    \int d^\dimD\ell\; P(\ell) = 0 .
\end{equation}
(ii)~\emph{Connection stems}: a connection line whose removal detaches a vacuum
subdiagram. In our computation, the integrand of these diagrams already vanishes after
contraction of the indices. A more general reason, pointed out to us by the AI
assistant Claude (Anthropic), is that such a line carries zero momentum: the
subdiagram is then a constant rank-3 tensor,
$\langle\tensor{\kns}{^\lambda_\mu_\nu}\rangle$, which cannot be built from
$\eta_{\mu\nu}$ alone and vanishes.
(iii)~\emph{Scaleless loops}, provided scalelessness is tested after shrinking the
contact lines: a loop with one massless graviton line and any number of connection
lines becomes a massless tadpole.
All three classes are therefore zero in dimensional regularization, which we use
throughout.

%a further modification is introduced by the change in 1P irreducible definition

\paragraph*{Results} \label{resChap}
A necessary test of the cubic formalism, and of the correct implementation of the
diagrammatic rules, is the off-shell renormalization of pure gravity, described by
the Lagrangian~\eqref{eq:L_diag}, equivalent to~\eqref{eq:EH_kns}, with the gauge
fixing~\eqref{eq:FGF_def}. We do not expect anything new here: as argued above, the
first-order formulation must reproduce the known results. What changes is the
diagrammatic route by which they are reached, through the modified notion of
one-particle irreducibility and the additional connection-dependent vertices.

As in our previous work, the computation relies on a dedicated pipeline. The
topologies are generated with QGRAF~\cite{Nogueira:1991ex} and dressed with the
Feynman rules in FORM~\cite{Vermaseren:2000nd,Kuipers:2012rf}, and the UV divergent
parts are extracted with
FeynCalc~\cite{Mertig:1990an,Shtabovenko:2016sxi,Shtabovenko:2020gxv,Shtabovenko:2023idz}
and Package-X~\cite{Patel:2015tea}, interfaced through
FeynHelpers~\cite{Shtabovenko:2016whf}. In QGRAF, bridges of connection lines are
allowed, while those of graviton lines are excluded. Divergences are regulated
dimensionally, with $\dimD=4-2\epsilon$.

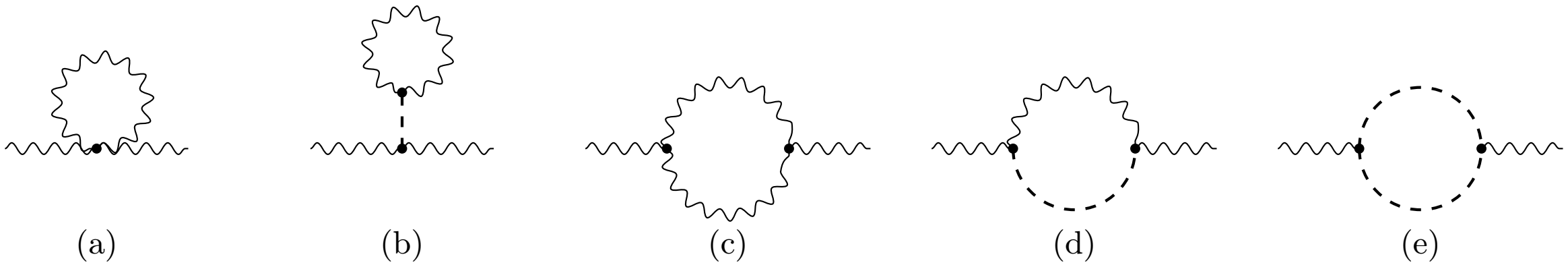
\begin{figure*}[t]
    \centering
    \begin{tikzpicture}
        % (a) graviton tadpole on the quartic vertex
        \begin{scope}
            \draw[graviton] (-0.9,0) -- (0,0);
            \draw[graviton] (0,0) -- (0.9,0);
            \draw[graviton] (0,0) arc (-90:270:0.45);
            \fill (0,0) circle (1.4pt);
            \node at (0,-0.95) {(a)};
        \end{scope}
        % (b) connection stem
        \begin{scope}[xshift=3.0cm]
            \draw[graviton] (-0.9,0) -- (0,0);
            \draw[graviton] (0,0) -- (0.9,0);
            \draw[connection] (0,0) -- (0,0.55);
            \draw[graviton] (0,0.55) arc (-90:270:0.4);
            \fill (0,0) circle (1.4pt); \fill (0,0.55) circle (1.4pt);
            \node at (0,-0.95) {(b)};
        \end{scope}
        % (c) graviton bubble
        \begin{scope}[xshift=5.6cm]
            \draw[graviton] (-0.8,0) -- (0,0);
            \draw[graviton] (0,0) arc (180:0:0.6);
            \draw[graviton] (0,0) arc (180:360:0.6);
            \draw[graviton] (1.2,0) -- (2.0,0);
            \fill (0,0) circle (1.4pt); \fill (1.2,0) circle (1.4pt);
            \node at (0.6,-0.95) {(c)};
        \end{scope}
        % (d) graviton-connection bubble
        \begin{scope}[xshift=9.0cm]
            \draw[graviton] (-0.8,0) -- (0,0);
            \draw[graviton] (0,0) arc (180:0:0.6);
            \draw[connection] (0,0) arc (180:360:0.6);
            \draw[graviton] (1.2,0) -- (2.0,0);
            \fill (0,0) circle (1.4pt); \fill (1.2,0) circle (1.4pt);
            \node at (0.6,-0.95) {(d)};
        \end{scope}
        % (e) connection bubble
        \begin{scope}[xshift=12.4cm]
            \draw[graviton] (-0.8,0) -- (0,0);
            \draw[connection] (0,0) arc (180:0:0.6);
            \draw[connection] (0,0) arc (180:360:0.6);
            \draw[graviton] (1.2,0) -- (2.0,0);
            \fill (0,0) circle (1.4pt); \fill (1.2,0) circle (1.4pt);
            \node at (0.6,-0.95) {(e)};
        \end{scope}
    \end{tikzpicture}
    \caption{One-loop diagrams for the two-point function of background gravitons
    (external lines), without ghosts. Wavy internal lines are quantum gravitons,
    dashed lines connections. (a) and (d) are scaleless, (b) is a connection stem and
    (e) is a connection loop: they vanish by the rules
    around~\eqref{eq:vanish_cycle}, and only (c) contributes.}
    \label{fig:H2L1}
\end{figure*}

% ---------------------------------------------------------------------------
\textit{Pure gravity: the two-point function.}
The one-loop diagrams contributing to the two-point function are shown in
\cref{fig:H2L1}.\footnote{We do not compute the ghost loop diagrammatically: the ghosts do not
couple to the connection and, with our choice of gauge fixing, their contribution is
identical to the standard one, which we add in~\eqref{eq:CT_ghost}.} The result agrees with the literature, as we show below. It
provides, however, only a weak test of the rules for contact propagators: all
diagrams but one vanish by the rules around~\eqref{eq:vanish_cycle}, being either
scaleless, (a) and (d), a connection stem, (b), or a connection loop, (e).

The (off-shell) divergences of pure gravity are absorbed by the higher-order operators
\begin{equation}
    \label{eq:CT_grav}
    \begin{split}
    \Delta\mathcal{L}_\mathrm{grav} = \sqrt{-\gbg}\,\Big(&c_{R}\,\Rbg^2
    + c_{\mathrm{Ric}}\,\Rbg_{\mu\nu}\Rbg^{\mu\nu}\\
    &+ c_{\mathrm{Riem}}\,\Rbg_{\mu\nu\rho\sigma}\Rbg^{\mu\nu\rho\sigma}\Big),
    \end{split}
\end{equation}
where only $c_R - c_\mathrm{Riem}$ and $c_\mathrm{Ric}+4c_\mathrm{Riem}$ are fixed,
the remaining combination being the Gauss--Bonnet density. The diagrams of
\cref{fig:H2L1} give
\begin{equation}
    \label{eq:CT_grav_result}
    \begin{split}
        c_R - c_\mathrm{Riem} &= \frac{1}{16\pi^2\epsilon}\,\frac{17}{24},\\
        c_\mathrm{Ric} + 4c_\mathrm{Riem} &= -\frac{1}{16\pi^2\epsilon}\,\frac{55}{12},
    \end{split}
\end{equation}
while the ghost loop adds the standard
contribution~\cite{tHooft:1974toh}
\begin{equation}
    \label{eq:CT_ghost}
    \Delta\mathcal{L}_\mathrm{gh} = \frac{\sqrt{-\gbg}}{16\pi^2\epsilon}
    \left(\frac{17}{60}\,\Rbg{}^2 + \frac{7}{30}\,\Rbg_{\mu\nu}\Rbg{}^{\mu\nu}\right).
\end{equation}
Setting $c_\mathrm{Riem}=0$, the total is
\begin{equation}
    \label{eq:CT_grav_total}
    \Delta\mathcal{L}_\mathrm{grav} + \Delta\mathcal{L}_\mathrm{gh}
    = \frac{\sqrt{-\gbg}}{16\pi^2\epsilon}
    \left(\frac{119}{120}\,\Rbg{}^2 - \frac{87}{20}\,\Rbg_{\mu\nu}\Rbg{}^{\mu\nu}\right),
\end{equation}
which agrees (up to a sign convention) with the result of Ref.~\cite{Brandt:2025lkd} in
the same (Goldberg) parametrization (with their $\xi=1$).
% Conversion from the FeynCalc output: pi^2/EpsilonUV -> 1/(16 pi^2 eps); kG = kappa/2,
% H_pipeline = 2 H_paper. Pipeline: ctRic2 = -4 ctRie2 - 55 pi^2/(12 eps),
% ctRsc2 = ctRie2 + 17 pi^2/(24 eps)  [AUTOMATA_pure_Cubic/FeynCalc/uvpartModPureGrav.m]

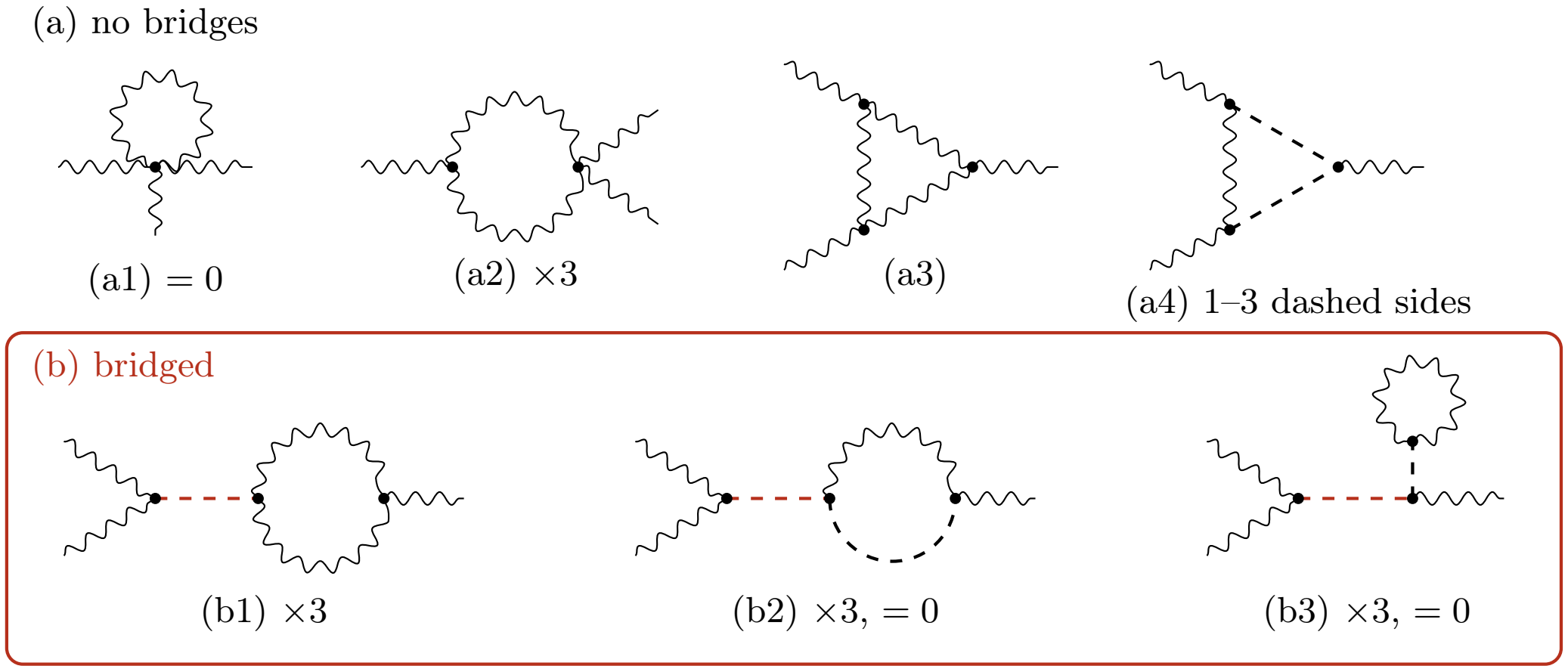
\begin{figure*}[t]
    \centering
    \begin{tikzpicture}
        % ---------------- row (a): no bridges ----------------
        \node[anchor=west] at (-1.2,1.25) {(a) no bridges};
        % (a1) tadpole on quintic vertex
        \begin{scope}
            \draw[graviton] (-0.85,0) -- (0,0);
            \draw[graviton] (0,0) -- (0.85,0);
            \draw[graviton] (0,0) -- (0,-0.6);
            \draw[graviton] (0,0) arc (-90:270:0.4);
            \fill (0,0) circle (1.4pt);
            \node at (0,-1.0) {(a1) $=0$};
        \end{scope}
        % (a2) bubble
        \begin{scope}[xshift=2.6cm]
            \draw[graviton] (-0.8,0) -- (0,0);
            \draw[graviton] (0,0) arc (180:0:0.55);
            \draw[graviton] (0,0) arc (180:360:0.55);
            \draw[graviton] (1.1,0) -- (1.8,0.5);
            \draw[graviton] (1.1,0) -- (1.8,-0.5);
            \fill (0,0) circle (1.4pt); \fill (1.1,0) circle (1.4pt);
            \node at (0.55,-0.95) {(a2) $\times 3$};
        \end{scope}
        % (a3) graviton triangle
        \begin{scope}[xshift=6.2cm]
            \coordinate (A) at (0,0.55); \coordinate (B) at (0,-0.55); \coordinate (C) at (0.95,0);
            \draw[graviton] (-0.7,0.9) -- (A); \draw[graviton] (-0.7,-0.9) -- (B);
            \draw[graviton] (C) -- (1.7,0);
            \draw[graviton] (A) -- (B); \draw[graviton] (A) -- (C); \draw[graviton] (B) -- (C);
            \fill (A) circle (1.4pt); \fill (B) circle (1.4pt); \fill (C) circle (1.4pt);
            \node at (0.45,-0.95) {(a3)};
        \end{scope}
        % (a4) triangles with connection lines
        \begin{scope}[xshift=9.4cm]
            \coordinate (A) at (0,0.55); \coordinate (B) at (0,-0.55); \coordinate (C) at (0.95,0);
            \draw[graviton] (-0.7,0.9) -- (A); \draw[graviton] (-0.7,-0.9) -- (B);
            \draw[graviton] (C) -- (1.7,0);
            \draw[graviton] (A) -- (B); \draw[connection] (A) -- (C); \draw[connection] (B) -- (C);
            \fill (A) circle (1.4pt); \fill (B) circle (1.4pt); \fill (C) circle (1.4pt);
            \node at (0.6,-1.2) {(a4) 1--3 dashed sides};
        \end{scope}
        % ---------------- row (b): bridged ----------------
        \draw[BrickRed, rounded corners, thick] (-1.3,-1.45) rectangle (12.3,-4.35);
        \node[anchor=west, BrickRed] at (-1.2,-1.75) {(b) bridged};
        % (b1) bridge to graviton bubble
        \begin{scope}[yshift=-2.9cm]
            \coordinate (V) at (0,0);
            \draw[graviton] (-0.8,0.5) -- (V); \draw[graviton] (-0.8,-0.5) -- (V);
            \draw[connection, BrickRed] (V) -- (0.9,0);
            \draw[graviton] (0.9,0) arc (180:0:0.55);
            \draw[graviton] (0.9,0) arc (180:360:0.55);
            \draw[graviton] (2.0,0) -- (2.7,0);
            \fill (V) circle (1.4pt); \fill (0.9,0) circle (1.4pt); \fill (2.0,0) circle (1.4pt);
            \node at (0.95,-1.0) {(b1) $\times 3$};
        \end{scope}
        % (b2) bridge to graviton-connection bubble
        \begin{scope}[xshift=5.0cm, yshift=-2.9cm]
            \coordinate (V) at (0,0);
            \draw[graviton] (-0.8,0.5) -- (V); \draw[graviton] (-0.8,-0.5) -- (V);
            \draw[connection, BrickRed] (V) -- (0.9,0);
            \draw[graviton] (0.9,0) arc (180:0:0.55);
            \draw[connection] (0.9,0) arc (180:360:0.55);
            \draw[graviton] (2.0,0) -- (2.7,0);
            \fill (V) circle (1.4pt); \fill (0.9,0) circle (1.4pt); \fill (2.0,0) circle (1.4pt);
            \node at (0.95,-1.0) {(b2) $\times 3$, $=0$};
        \end{scope}
        % (b3) bridge ending on a connection stem
        \begin{scope}[xshift=10.0cm, yshift=-2.9cm]
            \coordinate (V) at (0,0);
            \draw[graviton] (-0.8,0.5) -- (V); \draw[graviton] (-0.8,-0.5) -- (V);
            \draw[connection, BrickRed] (V) -- (1.0,0);
            \draw[graviton] (1.0,0) -- (1.8,0);
            \draw[connection] (1.0,0) -- (1.0,0.5);
            \draw[graviton] (1.0,0.5) arc (-90:270:0.35);
            \fill (V) circle (1.4pt); \fill (1.0,0) circle (1.4pt); \fill (1.0,0.5) circle (1.4pt);
            \node at (0.6,-1.0) {(b3) $\times 3$, $=0$};
        \end{scope}
    \end{tikzpicture}
    \caption{One-loop diagram classes for the three-point function of background
    gravitons (external lines), up to permutations of the external legs. (a) Diagrams
    selected by a standard 1PI criterion; diagrams with three dashed sides vanish.
    (b) Bridged diagrams: a tree vertex with one quantum connection leg (red) is
    joined to a one-loop subdiagram. They are only apparently reducible and must be
    included.}
    \label{fig:H3L1}
\end{figure*}

% ---------------------------------------------------------------------------
\textit{Pure gravity: the three-point function and the bridges.}
The three-point function offers a sharper test of our setup. At one loop, in the
background-covariant quantization adopted here, background gauge invariance fixes its
divergence in terms of the two-point counterterm~\eqref{eq:CT_grav_result}. The
three-point function can thus only confirm the two-point result, which provides a
further consistency check of our pipeline and, in our case, a test of the new
diagrammatic rules. Of the 21 diagrams generated, nine are bridged, row (b) of
\cref{fig:H3L1}, and would be discarded by a standard 1PI selection. Unlike the
two-point case, we can check directly that they are needed: including them, the
divergence is fully absorbed by~\eqref{eq:CT_grav_result}, while without them a
non-vanishing remainder is left.

% Denoting by $\Delta_3$ the divergent part of the three-point function left over after
% inserting the counterterm~\eqref{eq:CT_grav_result}, we find
% \begin{equation}
%     \label{eq:Delta3}
%     \Delta_3\big|_{\text{(a)+(b)}} = 0, \qquad
%     \Delta_3\big|_{\text{(a) only}} \neq 0 .
% \end{equation}
% Pipeline output, (a) only (FeynCalcTest3PHHHRed.nb):
% -(I Pi^2 kG^3/(24 eps)) (P22^2(151P11^2+281P11P12+318P12^2)+P12P22(161P11^2+94P11P12+70P12^2)
%   -10P12^3(5P11+14P12)+6P22^3(29P11+41P12));  full set (21 diagrams): 0.

% ---------------------------------------------------------------------------
\textit{Scalar matter with non-minimal coupling.}
We now couple a massive scalar,
\begin{equation}
    \label{eq:L_scalar}
    \begin{split}
        \mathcal{L}_\phi &= \sqrt{-\gfull}\left[\frac{1}{2}\,\partial_\mu\phi\,\partial^\mu\phi
        - \frac{1}{2}\,M^2\phi^2 - \frac{1}{2}\,\xi\,\mathcal{R}\,\phi^2\right],\\
        \mathcal{R} &=
        \begin{cases}
            R(\gfull) & \quad \text{(i)},\\
            \gfull^{\mu\nu}R_{\mu\nu}(\kns) & \quad \text{(ii)},
        \end{cases}
    \end{split}
\end{equation}
with the non-minimal coupling built either (i) from the metric curvature or (ii) from
the curvature of the independent connection. In case (ii) the connection couples to
$\phi$, but its propagator is still a contact term, and the rules apply unchanged.
Unlike the metric density, the scalar is not split into a background and a quantum
part: it carries no gauge symmetry of its own and does not enter the gauge
fixing~\eqref{eq:FGF_def}, so such a split would be redundant.

At one loop, the scalar contribution to the two-point function of background
gravitons is the same in the two cases. We have checked this explicitly; the result reproduces the
standard heat-kernel one~\cite{Vassilevich:2003xt}. Besides shifting $c_R$ and
$c_\mathrm{Ric}$ in~\eqref{eq:CT_grav} by $-\frac{1}{240}(1+20\xi+60\xi^2)$ and
$-\frac{1}{120}$, respectively (with $c_\mathrm{Riem}=0$ and in units of
$1/(16\pi^2\epsilon)$), it generates a cosmological constant and an Einstein--Hilbert
term, both vanishing for a massless scalar, which we include among the counterterms
below. We now focus on the functions with external scalars.
% Case (i) check, uvpartHH.m (Dec 22), pipeline units pi^2/eps -> 1/(16 pi^2 eps):
%   c_R - c_Riem = 17/24 - (1+20 xi+60 xi^2)/240,  c_Ric + 4 c_Riem = -55/12 - 1/120,
%   ctEH = -(M^2/12)(1+6xi), Lambda = -M^4/4.  Scalar part = -(1/2)[C^2/120 + (xi+1/6)^2 R^2/2]
%   (C^2 -> 2Ric^2 - 2R^2/3 via Gauss-Bonnet): standard scalar a_2.
%   Case (ii), PalaNonMin uvpartHH.m (Dec 22): identical to case (i).
%   Checked (Dec 26) against the a_4 formula of Vassilevich:2003xt, Sec. 4, with E = -xi R - M^2
%   and his R = -(our R) (opposite signature; conformal value here xi = -1/6): scalar part = -(1/2) a_4,
%   R^2, Ric^2, M^2 R and M^4 all match, signs included.

\begin{figure*}[t]
    \centering
    \begin{tikzpicture}[scalar/.style={thick}]
        % (a) graviton tadpole
        \begin{scope}
            \draw[scalar] (-0.85,0) -- (0.85,0);
            \draw[graviton] (0,0) arc (-90:270:0.4);
            \fill (0,0) circle (1.4pt);
            \node at (0,-0.75) {(a) $=0$};
        \end{scope}
        % (b) scalar-graviton bubble
        \begin{scope}[xshift=2.5cm]
            \draw[scalar] (-0.7,0) -- (0,0);
            \draw[graviton] (0,0) arc (180:0:0.55);
            \draw[scalar] (0,0) arc (180:360:0.55);
            \draw[scalar] (1.1,0) -- (1.8,0);
            \fill (0,0) circle (1.4pt); \fill (1.1,0) circle (1.4pt);
            \node at (0.55,-0.95) {(b)};
        \end{scope}
        % separator
        \draw[gray, dashed] (5.0,1.2) -- (5.0,-1.2);
        \node[anchor=west] at (5.2,1.15) {\small case (ii) only};
        % (c) connection loop tadpole
        \begin{scope}[xshift=6.3cm]
            \draw[scalar] (-0.85,0) -- (0.85,0);
            \draw[connection] (0,0) arc (-90:270:0.4);
            \fill (0,0) circle (1.4pt);
            \node at (0,-0.75) {(c) $=0$};
        \end{scope}
        % (d) connection stems
        \begin{scope}[xshift=8.6cm]
            \draw[scalar] (-0.85,0) -- (0.85,0);
            \draw[connection] (0,0) -- (0,0.5);
            \draw[scalar] (0,0.5) arc (-90:270:0.35);
            \fill (0,0) circle (1.4pt); \fill (0,0.5) circle (1.4pt);
            \node at (0,-0.75) {(d) $=0$};
        \end{scope}
        % (e) scalar-connection bubble
        \begin{scope}[xshift=10.6cm]
            \draw[scalar] (-0.7,0) -- (0,0);
            \draw[connection] (0,0) arc (180:0:0.55);
            \draw[scalar] (0,0) arc (180:360:0.55);
            \draw[scalar] (1.1,0) -- (1.8,0);
            \fill (0,0) circle (1.4pt); \fill (1.1,0) circle (1.4pt);
            \node at (0.55,-0.95) {(e)};
        \end{scope}
    \end{tikzpicture}
    \caption{One-loop diagrams for the scalar two-point function. Solid lines are
    scalars, wavy lines gravitons, dashed lines connections. Diagrams (c)--(e) appear
    only in case (ii); (d) stands for two connection stems, ending on a scalar or on a
    graviton loop. (a) is scaleless, (c) is a connection loop and (d) is a stem:
    they vanish by the rules around~\eqref{eq:vanish_cycle}.}
    \label{fig:fi2L1}
\end{figure*}
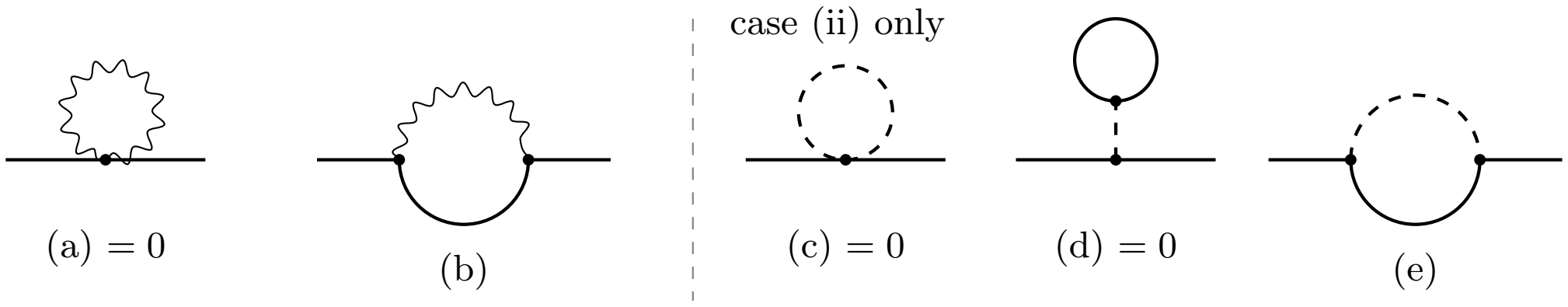

\textit{Scalar two-point function.}
The diagrams are shown in \cref{fig:fi2L1}: two in case (i), six in case (ii). By the
rules around~\eqref{eq:vanish_cycle}, only the scalar--graviton bubble survives in
case (i); in case (ii) the scalar--connection bubble survives as well, and reduces to
a massive scalar tadpole once the contact line is shrunk.

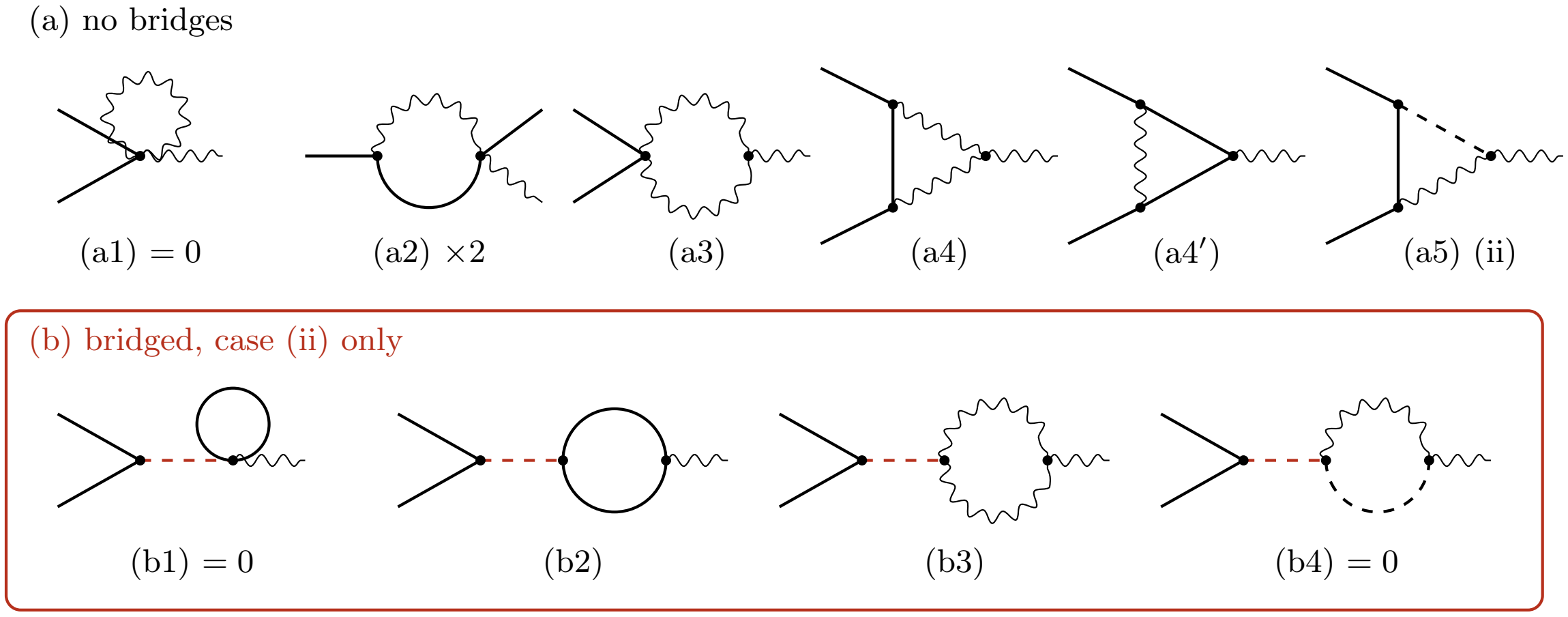
\begin{figure*}[t]
    \centering
    \begin{tikzpicture}[scalar/.style={thick}]
        % ---------------- row (a): no bridges ----------------
        \node[anchor=west] at (-1.2,1.3) {(a) no bridges};
        % (a1) tadpoles
        \begin{scope}
            \draw[scalar] (-0.8,0.45) -- (0,0); \draw[scalar] (-0.8,-0.45) -- (0,0);
            \draw[graviton] (0,0) -- (0.8,0);
            \draw[graviton] (0,0) arc (-90:270:0.38);
            \fill (0,0) circle (1.4pt);
            \node at (0,-0.95) {(a1) $=0$};
        \end{scope}
        % (a2) scalar-graviton bubble, background on one vertex
        \begin{scope}[xshift=2.3cm]
            \draw[scalar] (-0.7,0) -- (0,0);
            \draw[graviton] (0,0) arc (180:0:0.5);
            \draw[scalar] (0,0) arc (180:360:0.5);
            \draw[scalar] (1.0,0) -- (1.6,0.45);
            \draw[graviton] (1.0,0) -- (1.6,-0.45);
            \fill (0,0) circle (1.4pt); \fill (1.0,0) circle (1.4pt);
            \node at (0.5,-0.95) {(a2) $\times2$};
        \end{scope}
        % (a3) graviton bubble
        \begin{scope}[xshift=4.9cm]
            \draw[scalar] (-0.7,0.45) -- (0,0); \draw[scalar] (-0.7,-0.45) -- (0,0);
            \draw[graviton] (0,0) arc (180:0:0.5);
            \draw[graviton] (0,0) arc (180:360:0.5);
            \draw[graviton] (1.0,0) -- (1.6,0);
            \fill (0,0) circle (1.4pt); \fill (1.0,0) circle (1.4pt);
            \node at (0.5,-0.95) {(a3)};
        \end{scope}
        % (a4) triangles: background graviton on a graviton or on a scalar line
        \begin{scope}[xshift=7.3cm]
            \coordinate (A) at (0,0.5); \coordinate (B) at (0,-0.5); \coordinate (C) at (0.9,0);
            \draw[scalar] (-0.7,0.85) -- (A); \draw[scalar] (-0.7,-0.85) -- (B);
            \draw[graviton] (C) -- (1.6,0);
            \draw[scalar] (A) -- (B); \draw[graviton] (A) -- (C); \draw[graviton] (B) -- (C);
            \fill (A) circle (1.4pt); \fill (B) circle (1.4pt); \fill (C) circle (1.4pt);
            \node at (0.45,-0.95) {(a4)};
        \end{scope}
        \begin{scope}[xshift=9.7cm]
            \coordinate (A) at (0,0.5); \coordinate (B) at (0,-0.5); \coordinate (C) at (0.9,0);
            \draw[scalar] (-0.7,0.85) -- (A); \draw[scalar] (-0.7,-0.85) -- (B);
            \draw[graviton] (C) -- (1.6,0);
            \draw[graviton] (A) -- (B); \draw[scalar] (A) -- (C); \draw[scalar] (B) -- (C);
            \fill (A) circle (1.4pt); \fill (B) circle (1.4pt); \fill (C) circle (1.4pt);
            \node at (0.45,-0.95) {(a4$'$)};
        \end{scope}
        % (a5) connection versions
        \begin{scope}[xshift=12.2cm]
            \coordinate (A) at (0,0.5); \coordinate (B) at (0,-0.5); \coordinate (C) at (0.9,0);
            \draw[scalar] (-0.7,0.85) -- (A); \draw[scalar] (-0.7,-0.85) -- (B);
            \draw[graviton] (C) -- (1.6,0);
            \draw[scalar] (A) -- (B); \draw[connection] (A) -- (C); \draw[graviton] (B) -- (C);
            \fill (A) circle (1.4pt); \fill (B) circle (1.4pt); \fill (C) circle (1.4pt);
            \node at (0.6,-0.95) {(a5) (ii)};
        \end{scope}
        % ---------------- row (b): bridged ----------------
        \draw[BrickRed, rounded corners, thick] (-1.3,-1.5) rectangle (13.6,-4.4);
        \node[anchor=west, BrickRed] at (-1.2,-1.8) {(b) bridged, case (ii) only};
        % (b1) bridge to massive tadpole
        \begin{scope}[yshift=-2.95cm]
            \coordinate (V) at (0,0);
            \draw[scalar] (-0.8,0.45) -- (V); \draw[scalar] (-0.8,-0.45) -- (V);
            \draw[connection, BrickRed] (V) -- (0.9,0);
            \draw[graviton] (0.9,0) -- (1.6,0);
            \draw[scalar] (0.9,0) arc (-90:270:0.35);
            \fill (V) circle (1.4pt); \fill (0.9,0) circle (1.4pt);
            \node at (0.5,-1.0) {(b1) $=0$};
        \end{scope}
        % (b2) bridge to scalar bubble
        \begin{scope}[xshift=3.3cm, yshift=-2.95cm]
            \coordinate (V) at (0,0);
            \draw[scalar] (-0.8,0.45) -- (V); \draw[scalar] (-0.8,-0.45) -- (V);
            \draw[connection, BrickRed] (V) -- (0.8,0);
            \draw[scalar] (0.8,0) arc (180:0:0.5);
            \draw[scalar] (0.8,0) arc (180:360:0.5);
            \draw[graviton] (1.8,0) -- (2.4,0);
            \fill (V) circle (1.4pt); \fill (0.8,0) circle (1.4pt); \fill (1.8,0) circle (1.4pt);
            \node at (0.9,-1.0) {(b2)};
        \end{scope}
        % (b3) bridge to graviton bubble
        \begin{scope}[xshift=7.0cm, yshift=-2.95cm]
            \coordinate (V) at (0,0);
            \draw[scalar] (-0.8,0.45) -- (V); \draw[scalar] (-0.8,-0.45) -- (V);
            \draw[connection, BrickRed] (V) -- (0.8,0);
            \draw[graviton] (0.8,0) arc (180:0:0.5);
            \draw[graviton] (0.8,0) arc (180:360:0.5);
            \draw[graviton] (1.8,0) -- (2.4,0);
            \fill (V) circle (1.4pt); \fill (0.8,0) circle (1.4pt); \fill (1.8,0) circle (1.4pt);
            \node at (0.9,-1.0) {(b3)};
        \end{scope}
        % (b4) vanishing bridged
        \begin{scope}[xshift=10.7cm, yshift=-2.95cm]
            \coordinate (V) at (0,0);
            \draw[scalar] (-0.8,0.45) -- (V); \draw[scalar] (-0.8,-0.45) -- (V);
            \draw[connection, BrickRed] (V) -- (0.8,0);
            \draw[graviton] (0.8,0) arc (180:0:0.5);
            \draw[connection] (0.8,0) arc (180:360:0.5);
            \draw[graviton] (1.8,0) -- (2.4,0);
            \fill (V) circle (1.4pt); \fill (0.8,0) circle (1.4pt); \fill (1.8,0) circle (1.4pt);
            \node at (0.9,-1.0) {(b4) $=0$};
        \end{scope}
    \end{tikzpicture}
    \caption{One-loop diagram classes for the scalar--scalar--graviton function, up to
    permutations of the external scalars. External solid lines are scalars, the external
    wavy line is the background graviton. (a) Diagrams selected by a standard 1PI
    criterion. (a1) stands for the tadpoles on the quartic and quintic vertices,
    vanishing as scaleless or as connection loops. (a5) stands for the bubbles and
    triangles of (a2)--(a4$'$) in which connection lines replace one or more internal
    graviton lines (case (ii) only): those containing a connection loop, or a single
    massless graviton line, vanish.
    (b) Bridged diagrams, present only in case (ii): the tree vertex couples the two
    external scalars to a single quantum connection (red). (b1) vanishes identically,
    since the $\phi\phi\Hbg\kns$ vertex is proportional to the total momentum of the two
    scalars, which is zero in the tadpole. (b4) also stands for the
    connection stems; these vanish by the rules around~\eqref{eq:vanish_cycle}.}
    \label{fig:fi2H1L1}
\end{figure*}

\textit{Scalar--scalar--graviton function.}
The diagram classes are shown in \cref{fig:fi2H1L1}. Case (i) has six diagrams, five
of which survive. Case (ii) has 23, of which 13 survive; six are bridged, row (b), and
two of these contribute.

The divergences with two external scalars and up to one background graviton, together
with the mass-dependent ones of the graviton two-point function, can be absorbed by
the set of operators
\begin{equation}
    \label{eq:CT_scalar}
    \begin{split}
        \Delta\mathcal{L}_\phi = \sqrt{-\gbg}\,\Big[&-\frac{2}{\kappa^2}
        \left(\delta_\Lambda + \delta_{\rm EH}\,\Rbg\right)\\
        &+ \frac{\delta_Z}{2}\,(\partial\phi)^2
        - \frac{\delta_M}{2}\,M^2\phi^2 - \frac{\delta_\xi}{2}\,\Rbg\,\phi^2\\
        &+ c_1\,\Rbg\,(\partial\phi)^2
        + c_2\,\Rbg{}^{\mu\nu}\partial_\mu\phi\,\partial_\nu\phi\\
        &+ c_3\,(\Box\phi)^2 + c_4\,\Rbg\,\phi\,\Box\phi\Big].
    \end{split}
\end{equation}
In case (ii), integrating out the connection yields the metric theory with the
additional interaction
\begin{equation}
    \label{eq:DeltaL_palatini}
    \Delta\mathcal{L}_{\rm (ii)-(i)} = -\frac{3\kappa^2\xi^2}{4}\,
    \frac{\sqrt{-\gfull}\,\phi^2(\partial\phi)^2}{1+\kappa^2\xi\phi^2/4},
\end{equation}
whose one-loop contributions account for the difference between the two cases.

The bridged diagrams of \cref{fig:fi2H1L1} are essential here as well, but their omission
is harder to detect than in pure gravity given that, even without them, the divergences are still
background covariant.
\begin{table}[t]
    \centering
    \renewcommand{\arraystretch}{1.45}
    \footnotesize\setlength{\tabcolsep}{3.8pt}
    \begin{tabular}{lcc}
        \hline\hline
        & (i) metric & (ii) independent connection \\
        \hline
        $\delta_\Lambda$ & $\frac{1}{2}M^4$ & $\frac{1}{2}M^4$ \\
        $\delta_{\rm EH}$ & $\frac{M^2}{6}(1+6\xi)$ & $\frac{M^2}{6}(1+6\xi)$ \\
        $\delta_Z$ & $2M^2(3\xi^2-3\xi-2)$ & $-2M^2(2+3\xi)$ \\
        $\delta_M$ & $-2M^2(2+6\xi+3\xi^2)$ & $-4M^2(1+3\xi)$ \\
        $c_3$ & $\xi$ & $\xi$ \\
        $\delta_\xi$ & $\frac{M^2}{3}(13-18\xi-60\xi^2-36\xi^3)$ & $\frac{M^2}{3}(13-18\xi-57\xi^2)$ \\
        $c_1$ & $\frac{1}{6}(-1+22\xi+14\xi^2+18\xi^3)$ & $\frac{1}{6}(-1+22\xi+14\xi^2+18\xi^3)$ \\
        $c_2$ & $\frac{2}{3}(3+3\xi-\xi^2)$ & $\frac{2}{3}(3+3\xi-\xi^2)$ \\
        $c_4$ & $\frac{2}{3}\xi(9+7\xi)$ & $\frac{1}{6}\xi(36+31\xi+18\xi^2)$ \\
        \hline\hline
    \end{tabular}
    \caption{Off-shell one-loop counterterms~\eqref{eq:CT_scalar}, in units of
    $\kappa^2/(64\pi^2\epsilon)$, for a non-minimal coupling to (i) the metric
    curvature and (ii) the curvature of the independent connection.}
    \label{tab:scalar}
\end{table}
% Provenance (final runs, Dec 22): column (i) from AUTOMATA_pure_Cubic_Scalar_Carlo,
% column (ii) from AUTOMATA_pure_Cubic_Scalar_Carlo_PalaNonMin, files
% FeynCalc/uvpartFiFi.m (delta_Z, delta_M, c_3) and FeynCalc/uvpartfi2H1.m (delta_xi, c_1, c_2, c_4).
% Map: ctZk->delta_Z, ctMK2->delta_M, ctD4f2->c_3, ctfnmR->delta_xi, ctRD2f2->c_1,
%      ctRicD2f2->c_2, ctRfiBoxfi->c_4.
% delta_Lambda, delta_EH from FeynCalc/uvpartHH.m (same in both folders), normalised as eq:EH_kns:
%   -(2/kappa^2) delta_Lambda = Lam = -(M^4/4)/(16 pi^2 eps),
%   -(2/kappa^2) delta_EH = ctEH = -(M^2/12)(1+6xi)/(16 pi^2 eps).
% Diagrams: fi2L1 2 (i) / 6 (ii); fi2H1L1 6 (i) / 23 (ii), case (ii) survivors
%   5,6,7,8,9,13,14,18,19,20,21,22,23 (13 of 23); bridged 12-17, surviving 13,14 (12 has zero integrand).
% Check of eq:DeltaL_palatini: (ii)-(i) gives delta_Z: -6xi^2 M^2, delta_M: +6xi^2 M^2,
%   as from closing a scalar loop on phi^2(dphi)^2 (<phi^2>(dphi)^2 + <(dphi)^2>phi^2).
% Units: pipeline pi^2 kG^2/eps -> kG^2/(16 pi^2 eps) = kappa^2/(64 pi^2 eps), kG = kappa/2.

\paragraph*{Concluding remarks} \label{comments}
The equivalence between the first- and second-order formulations of gravity has been
established formally, at the level of the functional
integral~\cite{Brandt:2016eaj,Brandt:2025lkd}, and checked in explicit one-loop
computations~\cite{Alvarez:2017cvx,Brandt:2016eaj,Brandt:2025lkd}. We hope that our work
complements these results with a simple diagrammatic argument, valid at all loop orders.
The connection appears at most quadratically in the action and its propagator is a
contact term, so that every internal connection line can be shrunk to a point. What is
left are the diagrams of the second-order theory, and Green's functions with external connection legs are never needed along the way.

The argument extends to matter, as long as the connection remains an auxiliary field. A
non-minimal coupling to its curvature is no exception, but the equivalent second-order
theory is then the metric one supplemented by the
interaction~\eqref{eq:DeltaL_palatini}.

Ultimately, the cubic approach highlights the broad possibilities that field
redefinitions, supported by a suitable reorganization of the Feynman vertices, offer for
simplifying the heavy features of gravitational loop computations. Having clarified that
we can do without the extra complications introduced by the renormalization of connection
Green's functions, we expect the simple cubic formalism to be used to shed light on some
still unexplored aspects of gravity at the radiative level.

\begin{acknowledgments}
We are grateful to Will Barker and Claudio Corian\`o for discussions and drawing our attention 
to the latest progress on this subject.
We acknowledge the use of the AI assistant Claude (Anthropic) for cross-checks of the
computational pipeline, for the general argument behind the vanishing of connection
stems, and for editing the manuscript. The authors take full responsibility for its
content.
The work of C.~M. was supported by the Estonian Research Council grant PRG1677.
\end{acknowledgments}

\appendix
\section{Expansion of the first-order action}
\label{app:expansion}
We collect here the details of the expansion of~\eqref{eq:EH_kns} around flat space.
We start with some useful relations. 
The determinants of the metric and of the metric density are related by
\begin{equation}
    \label{eq:det_relation}
    \sqrt{-\gfull} = \left(-\Gfull\right)^{\frac{1}{\dimD-2}},
    \qquad
    \Gfull \equiv \det(\Gfull^{\mu\nu}).
\end{equation}
The derivative $\partial_\alpha\etaden^{\mu\nu}$ vanishes only in Cartesian coordinates, which we adopt throughout. Let $\etaden_{\mu\nu}$ denote the inverse of $\etaden^{\mu\nu}$: $\etaden_{\mu\alpha}\etaden^{\alpha\nu} = \tensor{\delta}{_\mu^\nu}$. The flat density is used to move indices of the perturbation density and of derivatives:
\begin{gather}
    \tensor{\Hfull}{^\mu_\nu} \coloneqq \etaden_{\nu\alpha}\Hfull^{\mu\alpha},
    \qquad\quad
    \Hfull_{\mu\nu} \coloneqq \etaden_{\mu\alpha}\etaden_{\nu\beta}\Hfull^{\alpha\beta},\nonumber\\
    \partial^\alpha \coloneqq \etaden^{\alpha\beta}\partial_\beta. \qquad
    \label{eq:H_index_lowering}
\end{gather}
From~\eqref{eq:Hfull_def}, the inverse metric reads
\begin{equation}
    \label{eq:hfull_def}
    \gfull^{\mu\nu} = \left(-\Gfull\right)^{-\frac{1}{\dimD-2}} \Gfull^{\mu\nu}
    = \eta^{\mu\nu} - \kappa \hfull^{\mu\nu} + \mathcal{O}(\kappa^2),
\end{equation}
where $\hfull^{\mu\nu}$, the usual perturbation of the inverse metric, is related to
the perturbation of the density by
\begin{equation}
    \label{eq:h_metic_H_density_relation}
    \hfull^{\mu\nu} = \Hfull^{\mu\nu}
    - \frac{1}{\dimD-2}\,\etaden^{\mu\nu}\,\tensor{\Hfull}{^\lambda_\lambda}.
\end{equation}
While $\eta^{\mu\nu}$ and $\hfull^{\mu\nu}$ have denisty weight zero, $\Hfull^{\mu\nu}$ and $\Gfull^{\mu\nu}$ have weight one. From~\eqref{eq:Hfull_def}, the inverse
density is given by the geometric series
\begin{equation}
    \label{eq:HfullInv_def}
    \Gfull_{\mu\nu} = \etaden_{\mu\nu} + \sum_{n=1}^{\infty}\kappa^n \Hfull^n_{\mu\nu},
\end{equation}
where $\Hfull^n_{\mu\nu} \coloneqq \tensor{\Hfull}{_\mu^{\alpha_1}}\tensor{\Hfull}{_{\alpha_1}^{\alpha_2}}\cdots\tensor{\Hfull}{_{\alpha_{n-1}}_\nu}$. Expanding \eqref{eq:EH_kns} using \eqref{eq:Hfull_def}, up to  total derivatives,
the Lagrangian reads:
\begin{equation}
    \label{eq:L_pert}
    \begin{split}
        \mathcal{L}_\mathrm{EH} =& -\frac{2}{\kappa^2}\,\etaden^{\mu\nu}
        \big(\tensor{\kns}{^\lambda_\lambda_\rho}\tensor{\kns}{^\rho_\nu_\mu}
        - \tensor{\kns}{^\lambda_\nu_\rho}\tensor{\kns}{^\rho_\lambda_\mu}\big)\\
        &+ \frac{2}{\kappa}\,\Hfull^{\mu\nu}
        \big(\partial_\lambda \tensor{\kns}{^\lambda_\nu_\mu}
        - \partial_\nu \tensor{\kns}{^\lambda_\lambda_\mu}\big)\\
        &+ \frac{2}{\kappa}\,\Hfull^{\mu\nu}
        \big(\tensor{\kns}{^\lambda_\lambda_\rho}\tensor{\kns}{^\rho_\nu_\mu}
        - \tensor{\kns}{^\lambda_\nu_\rho}\tensor{\kns}{^\rho_\lambda_\mu}\big).
    \end{split}
\end{equation}
The second line is responsible for the kinetic mixing of $\Hfull^{\mu\nu}$ and $\tensor{\kns}{^\lambda_\mu_\nu}$. Requiring the  cancellation of such mixing fixes the shift~\eqref{eq:kns_shift}
to
\begin{equation}
    \label{eq:knsShift_def}
    \begin{split}
    \tensor{S}{^\lambda_{\mu\nu}}  \coloneqq &\frac{1}{2}\Bigl[\partial_\mu\tensor{\Hfull}{^\lambda_\nu} + \partial_\nu\tensor{\Hfull}{^\lambda_\mu} - \partial^\lambda\Hfull_{\mu\nu}\\
    &- \frac{1}{\dimD-2}\big(\tensor{\delta}{^\lambda_\mu}\partial_\nu +\tensor{\delta}{^\lambda_\nu}\partial_\mu - \etaden_{\mu\nu}\,\partial^\lambda\big)\tensor{\Hfull}{^\sigma_\sigma}\Bigr].
    \end{split}
\end{equation}
Introducing the bilinear:
\begin{equation}
    \label{eq:B_def}
    B_{\mu\nu}(X,Y) \coloneqq \tensor{X}{^\lambda_\lambda_\rho}\tensor{Y}{^\rho_\nu_\mu}
    - \tensor{X}{^\lambda_\nu_\rho}\tensor{Y}{^\rho_\lambda_\mu},
\end{equation}
and performing the shift \eqref{eq:kns_shift} the Einstein-Hilbert Lagrangian~\eqref{eq:EH_kns} becomes:
\begin{equation}
    \label{eq:L_diag}
    \begin{split}
        \mathcal{L}_\mathrm{EH} =& -\frac{2}{\kappa^2}\,\etaden^{\mu\nu} B_{\mu\nu}(\kns,\kns) + \frac{1}{2}\,\partial_\lambda \Hfull_{\mu\nu}\,\partial^\lambda \Hfull^{\mu\nu}\\
        &- \frac{1}{2(\dimD-2)}\,\partial_\lambda \tensor{\Hfull}{^\mu_\mu}\,\partial^\lambda \tensor{\Hfull}{^\nu_\nu} - \partial_\mu \Hfull^{\mu\lambda}\,\partial^\nu \Hfull_{\nu\lambda}\\
        &+ \frac{2}{\kappa}\,\Hfull^{\mu\nu} B_{\mu\nu}(\kns,\kns) + 2\kappa\,\Hfull^{\mu\nu} B_{\mu\nu}(S,S)\\
        &+ 2\,\Hfull^{\mu\nu}\big[B_{\mu\nu}(\kns,S) + B_{\mu\nu}(S,\kns)\big].
    \end{split}
\end{equation}
% \begin{equation}
%     \label{eq:L_diag_old}
%     \begin{split}
%         \mathcal{L}_\mathrm{EH} =& -\frac{2}{\kappa^2}\,\etaden^{\mu\nu} B_{\mu\nu}(\kns,\kns)
%         + \frac{1}{2}\,\partial_\rho \Hfull_{\mu\nu}\,\partial^\rho \Hfull^{\mu\nu}
%         - \partial_\mu \Hfull^{\mu\nu}\,\partial^\rho \Hfull_{\rho\nu}\\
%         &- \frac{1}{2(\dimD-2)}\,\partial_\rho \tensor{\Hfull}{^\mu_\mu}\,\partial^\rho \tensor{\Hfull}{^\nu_\nu}
%         + \frac{2}{\kappa}\,\Hfull^{\mu\nu} B_{\mu\nu}(\kns,\kns\\
%         &+ 2\,\Hfull^{\mu\nu}\big[B_{\mu\nu}(\kns,S) + B_{\mu\nu}(S,\kns)\big]
%         + 2\kappa\,\Hfull^{\mu\nu} B_{\mu\nu}(S,S).
%     \end{split}
% \end{equation}

\section{Background-covariant gauge fixing}
\label{app:GF}
The background metric is the one associated with $\Gbg^{\mu\nu}$
through~\eqref{eq:Gfull_def} and~\eqref{eq:det_relation},
\begin{equation}
    \label{eq:gbg_explicit}
    \begin{split}
        \gbg^{\mu\nu} \coloneqq& \left(-\Gbg\right)^{-\frac{1}{\dimD-2}} \Gbg^{\mu\nu}\\
        =& \eta^{\mu\nu} - \kappa \,\hbg^{\mu\nu} + \mathcal{O}(\kappa^2),
    \end{split}
\end{equation}
with $\Gbg \equiv \det(\Gbg^{\mu\nu})$ and
\begin{equation}
    \label{eq:hbg_def}
    \hbg^{\mu\nu} = \Hbg^{\mu\nu}
    - \frac{1}{\dimD-2}\,\eta^{\mu\nu}\,\tensor{\Hbg}{^\lambda_\lambda}.
\end{equation}
Since under diffeomorphism $\Gfull^{\mu\nu}$ transforms with the Lie derivative 
$\mathscr{L}_\xi$, at fixed background the quantum field transforms as
\begin{equation}
    \label{eq:Hq_transf}
    \Hq^{\mu\nu} \to \Hq^{\mu\nu} + \mathscr{L}_\xi \Hq^{\mu\nu}
    - \frac{1}{\kappa}\,\mathscr{L}_\xi \Gbg^{\mu\nu},
\end{equation}
and the ghost action associated with~\eqref{eq:FGF_def} is
\begin{equation}
    \label{eq:Sgh}
    \begin{split}
        \mathcal{S}_\mathrm{gh} =
        % \int d^\dimD x\; \bar{c}_\mu\, \covdbg_\alpha
        % \Big(\mathscr{L}_\xi \Hq^{\alpha\mu}
        % - \frac{1}{\kappa}\,\mathscr{L}_\xi \Gbg^{\alpha\mu}\Big) \\
        \int d^\dimD x\;\; \bar{c}_\mu\, \covdbg_\alpha
        \Big[\mathscr{L}_c\big(\Hbg^{\alpha\mu} + \Hq^{\alpha\mu}\big)- \frac{1}{\kappa}\,\mathscr{L}_c \etaden^{\alpha\mu}\Big],
    \end{split}
\end{equation}
where $\covdbg = \partial + \gammabg - w\,\tr\,\gammabg$ for densities of
weight $w$, with $\gammabg$ the background Levi-Civita connection.

\bibliography{Manuscript}

\end{document}